\documentclass[11pt,a4pangbibliography,aps,superscriptaddress]{revtex4-2}
\usepackage[top=2 cm, bottom=2 cm, left=2 cm, right=2 cm]{geometry}
\usepackage[utf8]{inputenc}
\usepackage{array}
\usepackage{amsmath}
\usepackage{amsfonts}
\usepackage{amssymb}
\usepackage{graphicx} 
\usepackage{romannum}
\usepackage{braket}
\usepackage{xcolor}

\begin{document}
\title{Tunable dissipative solitons in a parametric oscillator based on atomic four-wave mixing}

\author{Sutapa Ghosh}
\email{sutapag@umd.edu}
\affiliation{Joint Quantum Institute, University of Maryland, College Park, Maryland 20742, USA}
\author{Brielle E. Anderson}
\affiliation{Department of Physics, The American University, Washington, DC, 20016, USA}
\author{Gregory Moille}
\affiliation{Joint Quantum Institute, University of Maryland, College Park, Maryland 20742, USA}
\author{Zhifan Zhou}
\affiliation{Joint Quantum Institute, University of Maryland, College Park, Maryland 20742, USA}
\author{Kevin Jones}
\affiliation{Department of Physics, Williams College, Williamstown, Massachusetts 01267, USA}
\author{Paul D. Lett}
\affiliation{Joint Quantum Institute, University of Maryland, College Park, Maryland 20742, USA}

\begin{abstract}
Temporal dissipative solitons are central to nonlinear photonics, yet conventional platforms such as optical fibers and microresonators provide limited dispersion tunability and weak nonlinearities. Here, we demonstrate a highly tunable soliton platform based on atom–light interactions in a rubidium-vapor optical parametric oscillator. A continuous-wave pump drives four-wave mixing in the vapor, generating probe and conjugate fields, one of which is fed back through a fiber loop to form the oscillator. By tuning the pump intensity and detuning, we control the dispersive properties and third-order nonlinearity of the medium, enabling the formation of diverse nonlinear states including bright and dark solitons, soliton crystals, dark–bright soliton pairs, platicons, and breather solitons. Unlike conventional systems, solitons emerge spontaneously without cavity scanning or pulsed excitation. The system isolates gain, dispersion, and nonlinearity within the atomic medium, allowing flexible cavity-length tuning without modifying other operating parameters. We introduce the technique of characterizing the solitonic states through the linewidth of the output intensity power spectrum, which remains independent of cavity length and is limited only by the experimental apparatus, indicating a high degree of phase coherence. This contrasts with conventional mode-locked states, where the linewidth scales inversely with the square of the cavity length. With pulse durations of $\sim100$~ns determined by the gain bandwidth of the four-wave mixing, the solitons can be directly detected for rapid and complete characterization. This platform offers a versatile route for exploring nonlinear optical dynamics and developing applications in quantum photonics and communication.
\end{abstract}

\maketitle

\section{Introduction}
Solitons are self-stabilizing pulses that maintain their shape as they propagate through nonlinear media~\cite{eilbeck_73,maimistov_10,kivshar_93,song_19}. They have been realized across a wide range of physical systems~\cite{mollenauer_80,strecker_02,zabusky_65} and manifest in several distinct forms, including bright solitons, dark solitons, breather solitons, and soliton crystals~\cite{wang_20}. These different soliton classes exhibit distinctive properties that can be tailored to specific applications, such as long-distance optical communication~\cite{kodama_94}, mode-locked lasers~\cite{grelu_12}, frequency-comb generation~\cite{boggio_22,moille_21}, and optical signal processing~\cite{doran_87}.

Atomic vapor systems provide a rich platform for exploring quantum phenomena~\cite{pezze_18,kani_14}, including superposition, entanglement, and quantum interference arising from light–matter interactions. These properties underpin key applications in precision sensing~\cite{kitching_18}, such as atomic clocks and magnetic field detectors, as well as in quantum information science~\cite{metcalfe_23}. The generation of solitons within atomic systems offers a promising route for imprinting quantum properties onto solitonic states. Such quantum solitons could serve as valuable resources for high-dimensional quantum systems~\cite{kues_17}, enabling multiple temporal and frequency modes for high-dimensional time-frequency entanglement. This capability is highly relevant to applications in quantum information processing~\cite{chang_25}, quantum-secure communication~\cite{zhong_15}, scalable quantum computing~\cite{benjamin_09}, and quantum metrology~\cite{koczor_20}.

High-Q microresonators are widely used platforms for generating diverse soliton states~\cite{kippenberg_18}. In these systems, light is confined to a small mode volume, enabling four-wave mixing driven by a continuous-wave or pulsed pump laser. Dissipative soliton formation requires a balance between dispersion and nonlinearity, as well as between parametric gain and cavity losses~\cite{hasegawa_73,hasegawa_73_2}. Through waveguide dispersion engineering, microresonators support bright~\cite{herr_14,yi_15} and dark solitons~\cite{xue_17}, as well as breather solitons exhibiting periodic temporal oscillations~\cite{yu_17}. More complex dispersion profiles enable dual-pumped operation and the simultaneous generation of bright and dark solitons~\cite{zhang_22}. In addition, flat-topped dissipative solitons, or platicons, have been demonstrated in normal-dispersion microresonators using techniques such as pump modulation, dispersion engineering, or self-injection locking~\cite{lobanov_15,fulop_18,li_25}. 

Atomic media exhibit highly tunable nonlinear and dispersive responses near resonance and can offer access to many of the same phenomena in a single system. In particular, four-wave mixing (FWM), a third-order nonlinear process, can generate strong optical nonlinearities and nonclassical light~\cite{glorieux_23}. Here, we study FWM in rubidium vapor for soliton generation, driven by a strong continuous-wave pump that produces probe and conjugate fields emitted at a small angle to each other. By feeding back one of the generated fields with appropriate phase matching through an adjustable cavity incorporating an optical fiber, we realize a singly-resonant optical parametric oscillator in which only one of the generated fields circulates, unlike microresonator-based platforms. Using this system, we observe all of the pulse dynamics that are usually observed in microresonator systems.

\section{Nonlinear atomic system}

The gain in FWM-based parametric oscillators is very high; for example, the single-pass gain through the medium can be on the order of 10. The gain, nonlinearity, and dispersion arise entirely from the atomic FWM spectrum, which is tens of MHz wide near the atomic resonance, and they are confined to the atomic medium, which occupies only a small fraction of the cavity. The fiber portion of the cavity does not contribute significantly to these parameters (see Supplemental Section IA). The primary loss in the system arises from coupling the FWM field into the fiber cavity. These features distinguish our system from microresonator-based platforms.

We demonstrate a wide range of soliton states controlled by the pump frequency detuning from atomic resonance ($\Delta$)—distinct from the cavity detuning used in optical microresonator systems—together with the pump power ($P_\text{pump}$), phase-matching angle ($\theta$), and cavity length ($L$). The cavity length, L is adjusted through different lengths of the optical fiber while the FWM gain cell is fixed in length. Detuning the pump from the atomic resonance provides coarse dispersion control, enabling a transition from bright to dark solitons.  Solitons form spontaneously in this cw-pumped system, without the need for special tuning or turn-on procedures to initiate them. Our system also allows independent adjustment of the cavity length without modifying the gain or dispersion. This capability enables pulse characterization through the low-noise output intensity power spectrum, which remain narrow and largely insensitive to $L$, indicating a high degree of phase coherence.

At larger detunings, we observe dark–bright soliton pairs at the probe and conjugate frequencies that circulate simultaneously in the cavity and that evolve into flat-topped pulse pairs resembling platicons as the detuning is further increased. Increasing the phase-matching angle ($\theta$) significantly modifies the dispersion and gain spectra, leading to the emergence of higher-order soliton crystals. Shorter cavities reveal breather solitons, characterized by periodic oscillations of the pulse envelope and the appearance of frequency-domain sidebands. The interplay of optical and atomic parameters provides access to a wide range of soliton dynamics, providing insight into their interconnections. The soliton pulses are approximately 100~ns long and can be measured directly using a photodetector. Although direct pulse measurement is not strictly necessary for studying soliton dynamics, it can be particularly useful for investigating more complex nonlinear dynamics, such as coupled dark–bright soliton pairs and breather solitons, where resolving the temporal evolution of the probe and conjugate fields simultaneously provides valuable insight into their dynamics. The pulse bandwidth is ultimately limited by the atomic FWM gain spectrum. Increasing the pump intensity can power-broaden the gain bandwidth to some extent, potentially reducing the pulse duration. Controlled generation of soliton states near rubidium resonances may enable applications in quantum communication~\cite{leuchs_99} and optical metrology~\cite{ma_04}, and Kerr-induced synchronization~\cite{moille_23}.

\begin{figure}[t]
\begin{center}
\includegraphics[width=\textwidth]{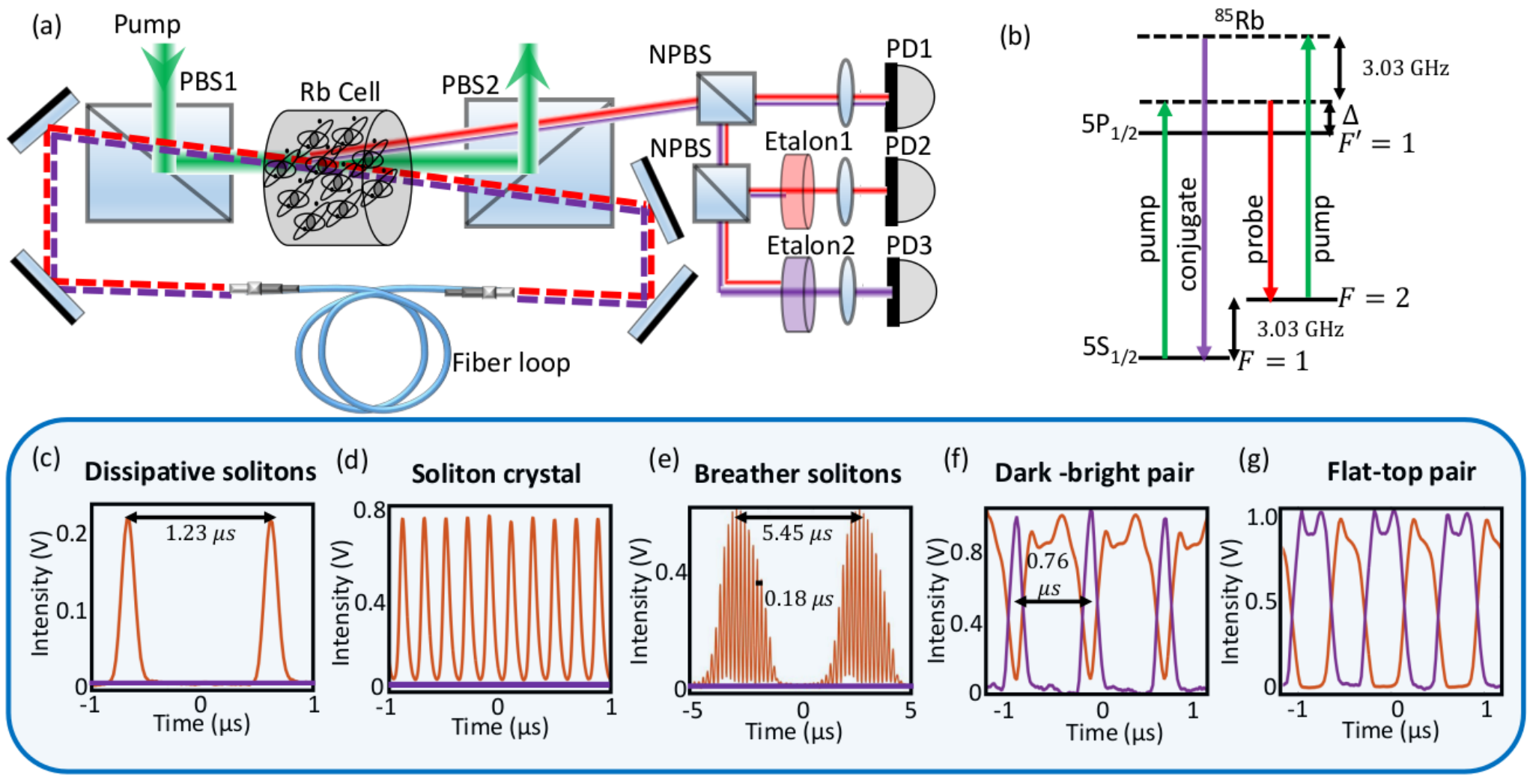}
\caption{{\bf Different soliton dynamics in a rubidium four-wave-mixing system.} (a) A strong pump beam ($P_\text{pump}=420$ mW) drives four-wave mixing in a Rb vapor cell, generating probe (red) and conjugate (purple) fields at small phase-matching angles ($\theta$) relative to the pump. One output arm is fed back through a fiber loop to form cavity of adjustable length $L$. (b) The pump detuning, $\Delta$, and atomic energy levels determine the probe and conjugate frequencies. Soliton pulses ($\sim100$ ns) are spectrally separated by etalons and detected with photodetectors (PD). NPBS: Non-polarizing beam splitter, PBS: Polarizing beam splitter. (c–g) Experimental soliton regimes at probe (red) and conjugate (purple) frequencies as $\Delta$, $L$, $P_\text{pump}$, and $\theta$ are varied. (c) Dissipative temporal solitons at the probe frequency with a repetition period of 1.23 $\mu$s ($L=250$ m, $P_\text{pump}=420$ mW, $\Delta=-5$ MHz, $\theta=1.53^\circ$). (d) Increasing $\Delta$ to 60 MHz forms a 7th-order soliton crystal. (e) For a reduced cavity length of 30 m, breather solitons are observed at $\Delta=10$ MHz, with a breathing period of 5.45 $\mu$s and a repetition period of 0.18 $\mu$s ($P_\text{pump}=360$ mW). (f) At $\theta=0.76^\circ$, a dark–bright soliton pair appears for $L=150$ m, $\Delta=140$ MHz and $P_\text{pump}=420$ mW. (g) At $\Delta=214$ MHz, the pulse pairs evolve into flat-topped “platicon-like" pulses. }
\label{fig1}
\end{center}
\end{figure}

\section{Experimental Set-up}

Figure 1(a) shows the experimental setup. The pump light is derived from a diode laser operating at 795 nm and amplified to a power of $P_\text{pump} \approx 420$ mW using a semiconductor tapered amplifier. The amplified beam passes through a 12-mm-long rubidium vapor cell heated to 110 °C. Within the cell, atoms interact with a pump beam of width approximately 1.5 mm ($1/e^2$~width), generating probe and conjugate fields that are spontaneously emitted at an angle $\theta \approx 0.76^\circ$–$1.56^\circ$ relative to the pump. Light from one emission path is coupled into an optical fiber of length $L$ (30 m – 250 m) and fed back into the cell to seed the FWM process, thereby forming a parametric oscillator. The main source of loss in this system is the coupling loss of the free-space light into the optical fiber, which is approximately $40\%$, resulting in an effective finesse of about 6. For a 150 m fiber the cavity linewidth would be approximately 200~kHz. The field from the opposite path is spectrally filtered using two temperature-tuned etalons, each resonant with either the probe or conjugate frequency, and then detected by a photodetector with a bandwidth of 150 MHz. Figure~1(b) shows the energy-level diagram of the $^{85}\mathrm{Rb}$ atom. The pump is detuned by $\Delta$ from the $5S_{1/2}(F=1) \rightarrow 5P_{1/2}(F'=1)$ transition. The generated probe and conjugate fields are located approximately $\pm 3$ GHz from the pump frequency. The probe field lies closer to the $5S_{1/2}(F=2) \rightarrow 5P_{1/2}(F'=1)$ transition and therefore experiences absorption that depends on the pump detuning. In contrast, the conjugate frequency is sufficiently far from any resonant transition that absorption is negligible.

Under this configuration, two FWM pathways are possible: either the probe or the conjugate field forms the cavity mode, while the complementary field is detected at the output. Near atomic resonance, strong absorption at the probe frequency suppresses the intracavity probe field, so the FWM pathway with conjugate field inside the cavity dominates, and the measured output appears at the probe frequency. Farther from resonance absorption decreases, allowing the intracavity probe field to grow as well. Competition between the two FWM pathways then makes both fields visible in the output. For most of the analysis, we monitor the output power as a function of pump detuning, which is controlled by scanning the diode-laser cavity and is calibrated on an absolute frequency scale using the $^{85}$Rb absorption spectrum, as described in Supplementary Section IF.

\begin{figure}[ht]
\begin{center}
\includegraphics[width=\textwidth]{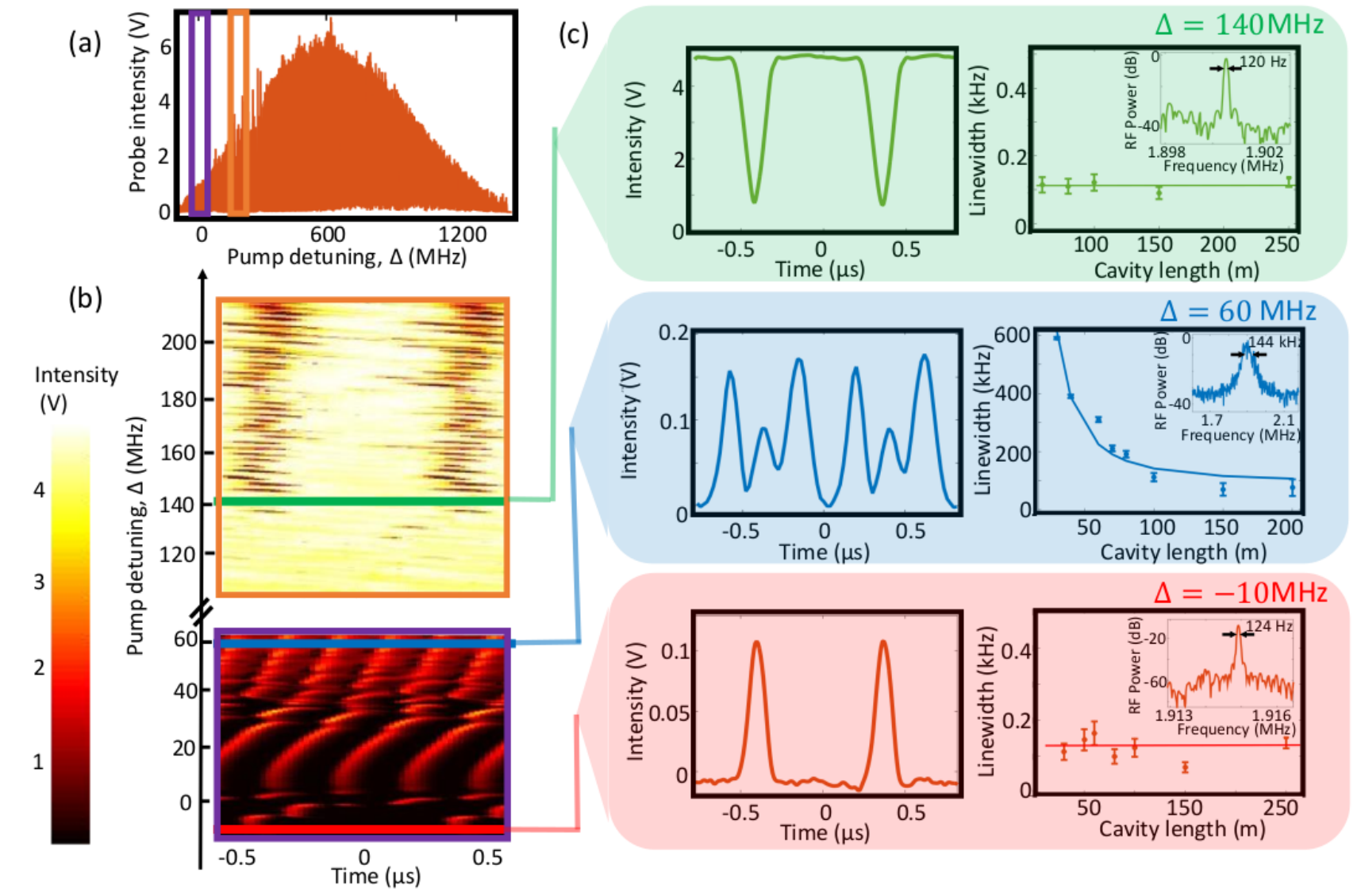}
\caption{\textbf{Characterization of the probe-field temporal dynamics.} (a) Output power of the probe field as the pump detuning is scanned in time. The top axis shows the pump detuning in frequency units, calibrated using the atomic rubidium spectrum. The measurements are performed with parameters, $L =150$~m, $\theta =0.76^\circ$, and $P_\text{pump}=420$~mW. (b) Two colored-boxed segments are selected from (a) and plotted as a function of "fast" time, on the order of the cavity round-trip time, over the calibrated detuning range. This produces a two-dimensional map illustrating the evolution of the pulse dynamics as the pump detuning is scanned. (c) Representative time traces of the different pulse regimes, corresponding to the color-coded bars in (b). As the detuning increases, the pulse dynamics evolve from single bright solitons (red) to multiple solitons circulating within a single round trip, followed by an unstable regime (blue), and finally to dark soliton states (green) at larger detunings. The power spectrum of the output intensity is measured using an RF spectrum analyzer, and the linewidth of the resonance peak is extracted as a function of cavity length. Both bright and dark soliton states exhibit linewidths of approximately 100 Hz that remain constant within experimental uncertainty for cavity lengths down to 30 m. In contrast, pulses in the unstable regime have linewidths in the hundreds of kilohertz and display a $1/L^2$ dependence.}
\label{fig2}
\end{center}
\end{figure}

\section{Results}

Our system enables control of the atomic response through multiple parameters. In Supplementary Section IA, we have calculated the response of a three-level system interacting with a strong pump light, and we show numerically that we can tune both the magnitude and the sign of the second-order dispersion by changing the pump detuning from the atomic resonance. Dispersion engineering in atomic media is a well-established phenomenon and has previously been demonstrated in four-wave mixing (FWM) system based on rubidium atoms through the observations of fast- and slow-light effects~\cite{Vogl_14,ryan_12}. We also observe a change in the output power as a function of detuning because the pump detuning modifies both the gain and the atomic absorption experienced by the optical fields in the medium. This behavior is reflected in the output pulse power: as the pump is detuned farther from the atomic resonance the output power initially increases, reaches a maximum when the gain and absorption losses are balanced, and then decreases as the atomic gain diminishes near the edge of the FWM spectrum. Fig. 1(c–g) show experimental results illustrating different soliton dynamics at the probe (red) and conjugate (purple) frequencies. Near atomic resonance, dissipative bright solitons appear at the probe frequency. As the pump detuning $\Delta$ increases, the bright soliton evolves into soliton crystals, with the maximum crystal order depending on system parameters. For example, at $\theta = 1.56^\circ$ and $L = 250$ m, soliton crystals up to the 7th order are observed (Fig. 1(d)). At shorter cavity lengths, breather solitons emerge at the same $\theta$, with the breathing period set by both $\Delta$ and $P_\text{pump}$. Fig. 1(e) shows a breather soliton at $P_\text{pump} = 360$ mW with a period of $5.45~\mu$s. When $\theta$ decreases to $0.76^\circ$, a dark–bright soliton pair forms at the probe and conjugate frequencies, evolving into flat-topped pulses resembling platicons at higher detuning. Figs. 1(f) and (g) show dark–bright soliton pairs for a cavity length of 150 m. Each of these cases is discussed in more detail in the following sections.

Figure 2 summarizes the evolution of the temporal dynamics of the probe-field as the pump detuning is varied for $L=150$ m (round-trip time 0.76 $\mu s$). Fig. 2(a) shows the photodetector output, with the time axis calibrated to frequency using the rubidium absorption spectrum (top axis). From these data, temporal segments corresponding to a single cavity round trip are extracted and plotted versus $\Delta$, as shown in Fig. 2(b). The two regions displayed correspond to the colored rectangles in Fig. 2(a). From this two-dimensional map, three representative pulse regimes are identified at different detunings and shown in Fig. 2(c). 

Near resonance, the cavity supports bright dissipative solitons (red region) with pulse widths of approximately 100 ns. The mode locking of these pulses can be verified by observing a pulse train consisting of pulses separated by a fixed cavity round-trip time. The Fourier transform of this pulse train reveals a well-defined and narrow RF peak at the cavity repetition frequency, along with its harmonics, indicating a stable and periodic pulse train circulating in the cavity. Our previous measurements show that the optical spectra retrieved from heterodyne measurements of the pulses using a frequency-shifted beam closely resemble the RF power spectra of the beat signals measured directly from the pulse train. The “unfolded” RF spectra obtained from the heterodyne measurements agree closely with the corresponding “folded” spectra from the Fourier transform in which the negative-frequency components are reflected about the center frequency to yield positive frequencies. As $\Delta$ increases, these single-soliton states evolve into soliton crystals, characterized by multiple solitons co-propagating within one cavity round trip. Further detuning leads to an intermediate unstable regime (blue), where the pulse train remains periodic but develops multiple peaks within each round trip. At larger detunings, the system transitions to dark or grey soliton states (green region).

To quantitatively assess the stability of these regimes, we analyze the power spectra of the output field measured with an RF spectrum analyzer with a resolution of 10 Hz. The linewidth of these resonances is extracted with 10 Hz resolution and measured as a function of cavity length, as shown in Fig. 2(c). In both bright and dark soliton regimes, the linewidth remains constant within experimental uncertainty for cavity lengths down to 30 m, indicating strong phase coherence. In contrast, pulses in the unstable regime exhibit a linewidth that scales as $1/L^2$. The soliton linewidth is approximately 100 Hz, primarily limited by residual cavity-length noise, whereas the unstable pulses show linewidths in the hundreds of kilohertz.

\begin{figure}[ht]
\begin{center}
\includegraphics[width=\textwidth]{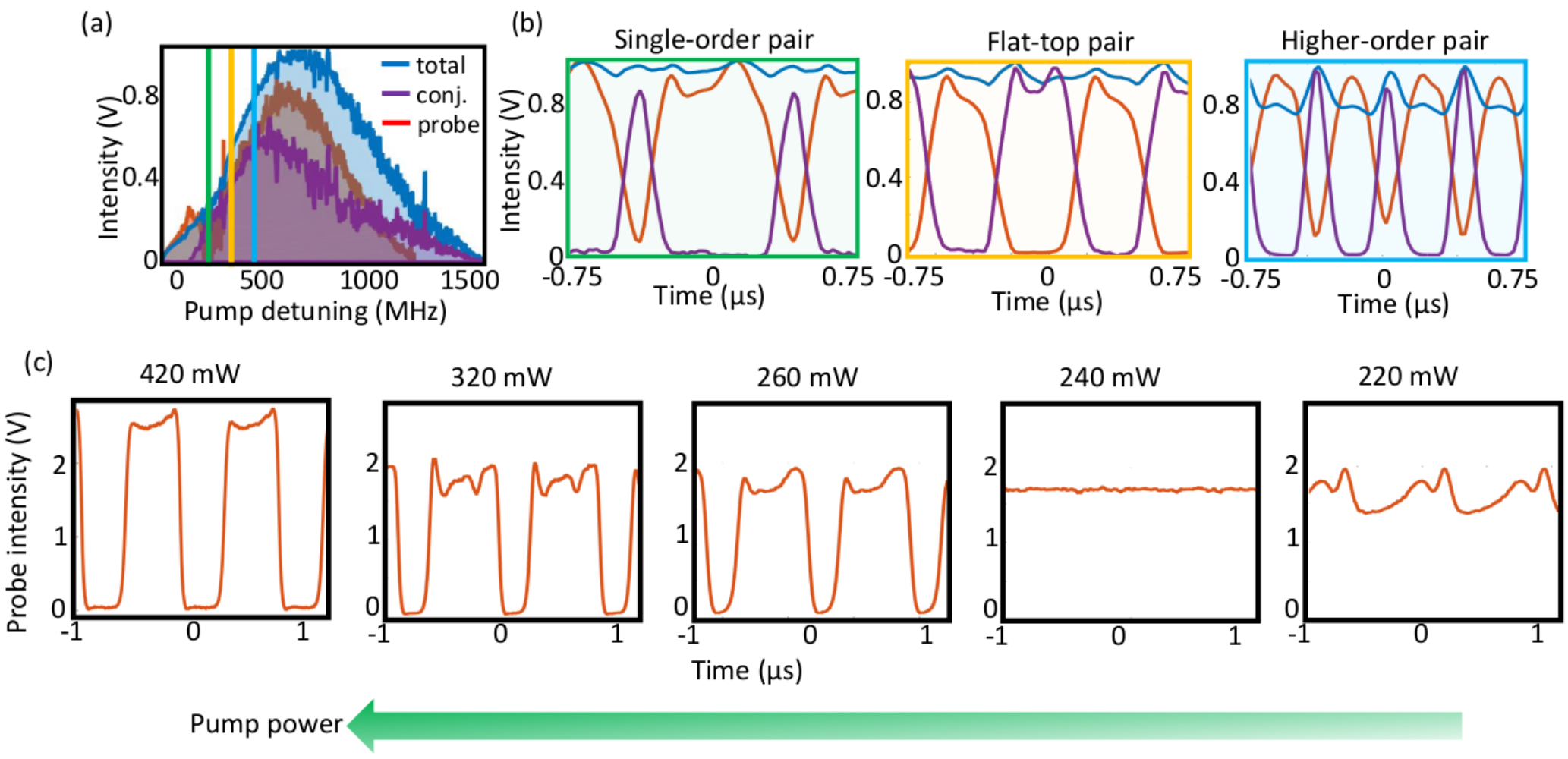}
\caption{{\bf Experimental results for the coupled dark-bright soliton pairs.} (a) The output pulse intensities as a function of pump detuning are shown for $P_\text{pump} =420$~mW and $L = 150$~m. The output is spectrally filtered and plotted as probe (red), conjugate (purple) and the total output power without spectral filtering (blue). (b) Time-domain traces of the separately-normalized pulses are recorded at different pump detunings, corresponding to the vertical lines in (a), illustrate the evolution of the dark solitons into platicon-type solitons with flat-topped intensity profiles, followed by a transition into higher-order soliton pairs. (c) To investigate the pump-power dependence, the flat-topped probe pulse (red) is examined as a function of pump power. As the pump power decreases, the flat-topped soliton evolves into a narrow-width dark soliton and eventually disappears below a threshold pump power.}
\label{fig3}
\end{center}
\end{figure} 

In this section, we discuss the conditions required to generate the dark–bright soliton pairs mentioned above. As the pump frequency is tuned farther from the atomic resonance, the resulting increase in intracavity power leads to coupling between the two FWM pathways (probe or conjugate circulating in the cavity). This gain competition results in the formation of a coupled soliton pair where both probe and conjugate modes compete for the available gain of the system leading to the cross saturation effect. At the output port, we observe a dark soliton at the probe frequency and a bright soliton at the conjugate frequency. The complementary fields—a bright soliton at the probe frequency and a dark soliton at the conjugate frequency—circulate inside the cavity. Figure 3(a) shows the experimental results where we have plotted the spectrally-filtered output power for the probe (red), conjugate (purple), and the unfiltered total field containing both frequency components (blue). For a pump power of 420 mW, the maximum observed output power reaches 30 mW at the pump detuning corresponding to the maximum gain of the system. Figure 3(b) shows the dark–bright soliton pair.

Notably, we observe the dark soliton at the probe frequency even when the second FWM pathway is suppressed by inserting an etalon resonant at the conjugate frequency into the cavity. This observation indicates that the sign of the effective dispersion also changes with detuning, as discussed in more detail in Supplementary Section ID.

As shown in Fig. 3(b), upon further increasing the pump detuning, the system undergoes a transition from dark solitons to flat-topped pulses. These pulses resemble “platicons,” which have been studied extensively in theory~\cite{lobanov_15} but have only been demonstrated experimentally in a limited number of systems~\cite{fulop_18, li_25}. The underlying physics of the coupled dark–bright soliton pair formed in our system is governed by gain competition between the probe and conjugate modes. With further increase in pump detuning, we observe a transition to higher-order dark–bright soliton pairs, in which multiple soliton-pairs circulate within a single cavity round trip. Fig. 3(c) shows the evolution of the output pulses at the probe frequency (red) as a function of pump power at a fixed detuning, illustrating the progression from flat-topped pulses to the dark solitons. This behavior can be attributed to the change in the magnitude of the dispersion induced by the atomic medium as the pump power is varied suggesting that the flat-topped pulses arise from coupled dark–bright soliton pairs.

\begin{figure}[ht]
\begin{center}
\includegraphics[width=\textwidth]{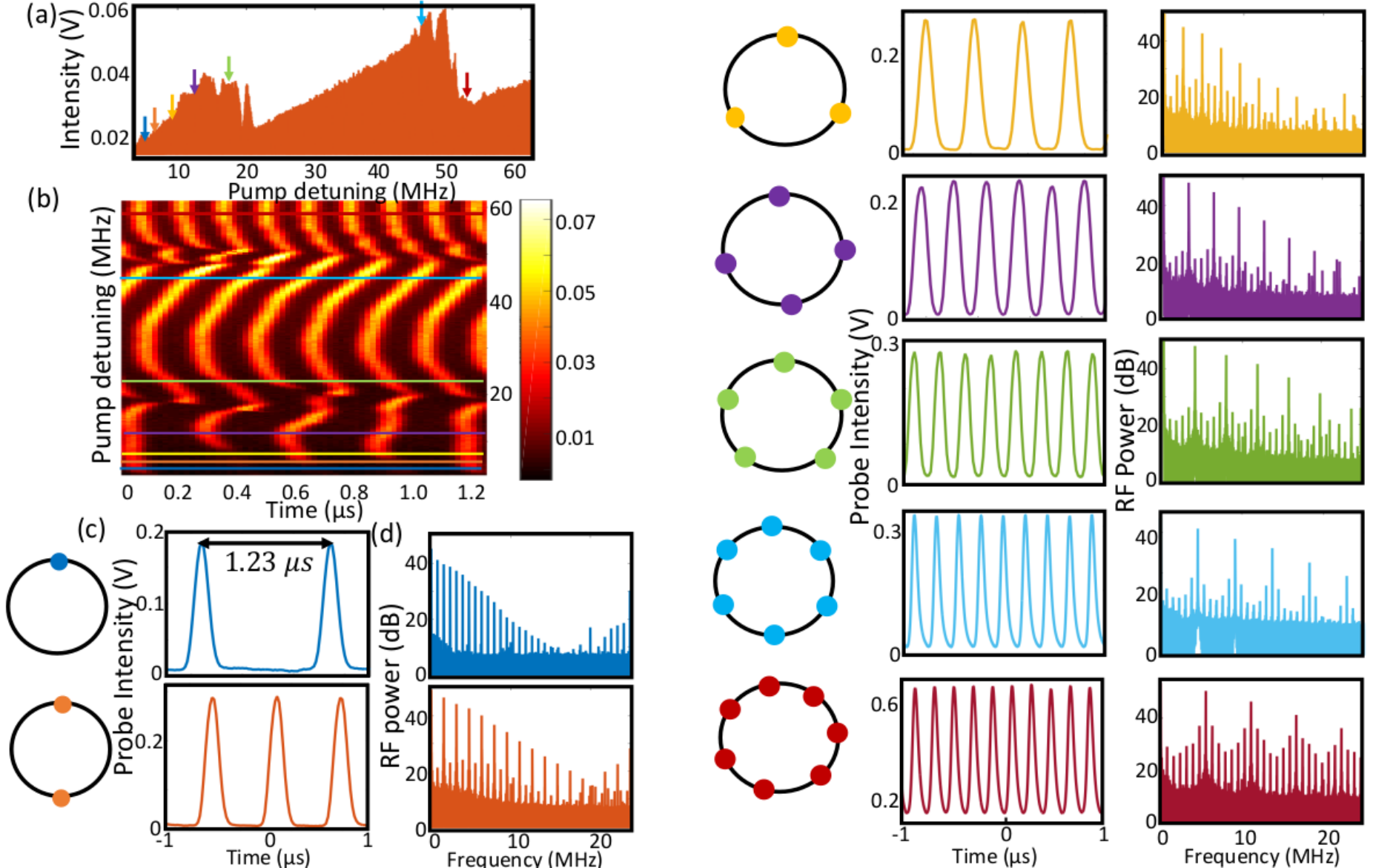}
\caption{{\bf Formation of soliton crystals.} (a) Soliton crystals of up to $7^ {th}$ order are shown for $L=250$~m, $\theta=1.53^\circ$, and $P_\text{pump}=420$~mW. (a) Discrete jumps in the output power indicate the onset of different soliton-crystal orders. (b) These abrupt power jumps are clearly visible in the two-dimensional map constructed from short temporal segments corresponding to a single cavity round trip as the pump detuning is scanned. (c) Representative experimental time-domain traces and the corresponding frequency spectra for each soliton-crystal order, along with schematic illustrations of the soliton patterns circulating in the ring cavity. In the FFT spectra, the spacing between the primary modes increases with soliton-crystal order, while each primary mode is surrounded by secondary modes. The spacing between the secondary modes is set by the cavity repetition rate.}
\label{fig4}
\end{center}
\end{figure}

Figure 4 summarizes the various soliton crystals observed in the system at larger phase-matching angles between the pump and the cavity field interacting with the rubidium atoms. Varying this angle significantly modifies the output-field dynamics. When $\theta$ is increased to $1.53^\circ$, the system no longer supports dark soliton states. Instead, an increasing number of solitons at the probe frequency circulate within a single cavity round trip, leading to the formation of higher-order soliton crystals. This behavior arises from changes in both the dispersion and the gain spectrum, as $\theta$ controls the spatial overlap between the pump and the cavity field. 
Fig. 4(a) shows the output power at the probe frequency as a function of pump detuning for $L=250$~m, corresponding to a cavity round-trip time of $1.23~\mu\text{s}$. Multiple discrete jumps in the output intensity are observed, indicating the onset of higher-order soliton crystal states. Fig.~4(b) presents a two-dimensional map of short temporal segments corresponding to a single round trip as the pump detuning is scanned, illustrating the evolution between different soliton crystal orders.
We find that the mode jumps are uneven, meaning that some crystal orders (e.g., the fifth mode in Fig.~4(a,b)) persist over a larger range of detuning. This uneven spacing is alignment-dependent and can be adjusted to shift the detuning positions of the crystal-order transitions. Representative time-domain traces and the corresponding frequency spectra for each crystal order are shown in Fig.~4(c). The RF spectrum is obtained directly by performing a fast Fourier transform (FFT) of the long-time-domain pulse train (50 ms). Higher-order soliton crystals are characterized in the frequency domain by the suppression of multiple cavity modes, with the number of suppressed modes depending on the soliton crystal order.  Self-organized Kerr soliton crystals have previously been reported in microresonator systems~\cite{cole_17}.

\begin{figure}[ht]
\begin{center}
\includegraphics[width=\textwidth]{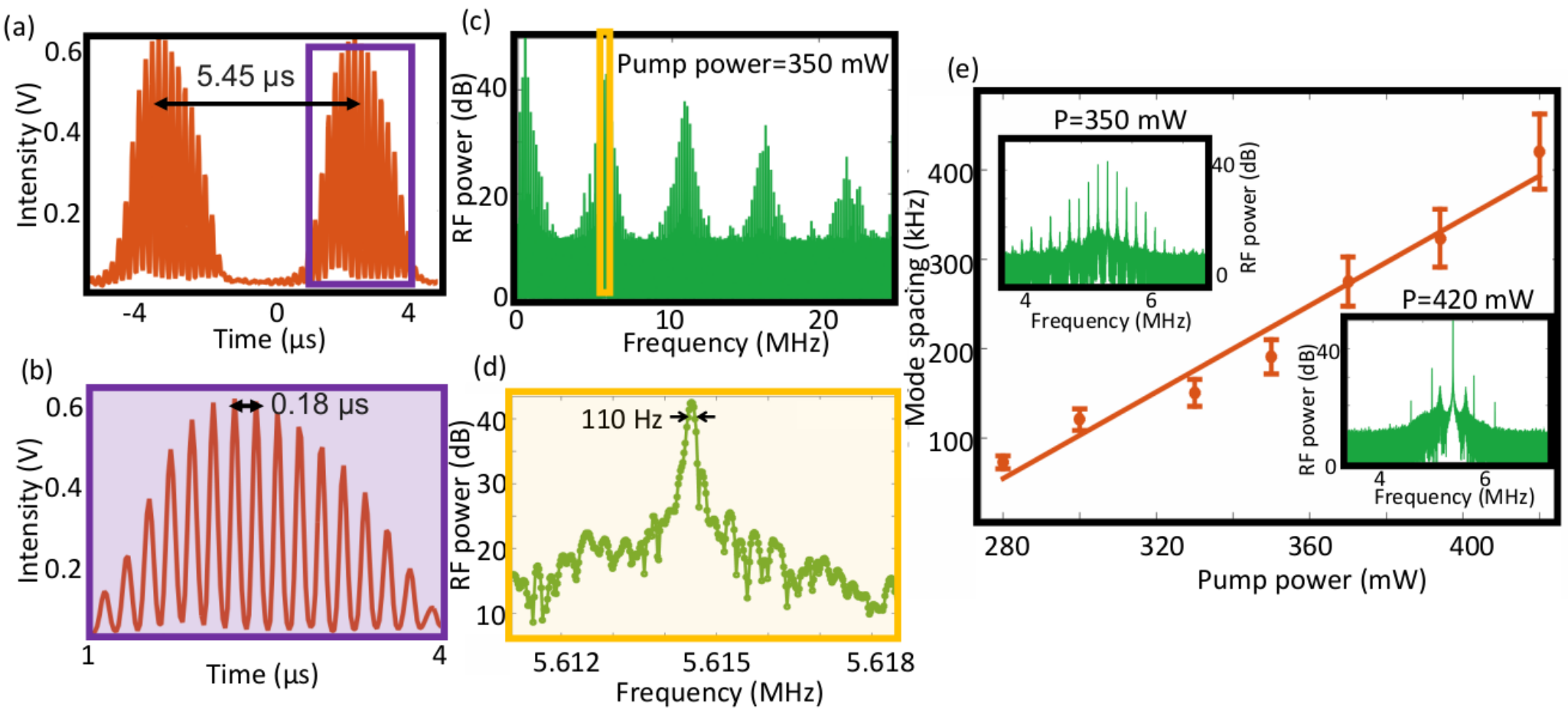}
\caption{{\bf Breather solitons due to the combined cavity and FWM induced modulational instabilities.} (a) For a shorter fiber loop (30 m), we observe an additional FWM-induced modulation which slowly modulates the pulses. The time trace of the probe output (red) at $P_\text{pump} = 350$~mW is shown, which is modulated at a frequency of 183 kHz (5.45 $\mu s$). (b) The expanded section from the box in (a) shows the primary pulses at the repetition period of 0.18 $\mu s$ given by $L=30$~m. (c) The corresponding FFT spectrum of the trace in (a) is plotted which shows the power spectrum around 5.6 MHz (1/0.18 $\mu$s). The additional modulation generates the sidebands around each primary beat peak in the spectrum. (d) The expanded region showing a single spectral line shows a linewidth of 110 Hz. (e) The FWM-induced modulation frequency is linearly proportional to the pump power. Inset plots show the spectra at 350~mW and 420~mW of pump power.}
\label{fig5}
\end{center}
\end{figure} 

Finally, we show the effects of two different modulational instability effects that exists in our system in Fig. 5. The soliton states discussed so far originate from the modulational instabilities (MI) at the cavity frequency, called cavity-induced MI, where periodic boundary conditions impose a modulation that evolves into soliton pulses repeating at the cavity round-trip rate~\cite{guo_14}. An additional, slower modulation arising from the third-order nonlinearity of the medium, corresponding to a FWM–induced modulational instability that depends on pump power and detuning. The coexistence of these two mechanisms gives rise to breather solitons, in which a slow envelope modulates a fast pulse train. Breather solitons are a general phenomenon and should also be present in the measurements presented above. Under the longer-cavity configurations, however, they are not resolved because the modulation frequency and the cavity repetition rate are too close to each other, making the modulation difficult to distinguish in the detected pulse train. To clearly observe this behavior, we used a shorter cavity with a 30-m fiber loop. In this configuration, the difference between the modulation frequency and the cavity repetition rate becomes more pronounced, allowing the modulation imposed on the detected pulses to be clearly resolved. This behavior is discussed in Supplementary Section IE, where we show that the FWM-induced modulation becomes distinguishable only when the cavity repetition rate exceeds the modulation frequency by approximately an order of magnitude.

In our experiment, the FWM-induced modulation frequency is approximately 400 kHz at a pump power of 420 mW. Fig. 5 summarizes the probe pulse dynamics for a 30 m cavity. Time-domain measurements [Figs. 5(a,b)] show primary pulses at the cavity repetition period of 0.18 $\mu s$ that are further modulated by a slow envelope with a period of $5.45~\mu s$ for $P_\text{pump}=350$~mW. In the frequency domain [Fig. 5(c)], each primary cavity mode is accompanied by FWM-induced sidebands, as revealed by the FFT of the 50-ms long pulse train shown in Fig. 5(a). The linewidths of these sidebands are approximately 100 Hz, comparable to that of the primary mode, indicating that phase coherence is preserved. The repetition-rate linewidth is measured using an electrical spectrum analyzer with a resolution bandwidth of 10 Hz. Fig. 5(e) shows a linear dependence of the FWM modulation frequency on the pump power, as shown in other works~\cite{tang_01}. Similar breather-soliton dynamics have also been reported in microresonator systems~\cite{cole_19}.

The generation of solitons can be modeled through the nonlinear Schrödinger equation (NLSE) with gain and loss terms. In the experiment, both the nonlinearity and dispersion arise exclusively from the atomic medium and are therefore localized to a short section of the cavity. The gain term in our model also originates from the atomic medium, whereas the dominant loss arises from the coupling of the intracavity field into the fiber loop, with coupling losses of approximately $40\%$. For numerical simplicity, however, we approximate these effects as being uniformly distributed along the entire cavity length. Under this assumption, we study the propagation of one of the FWM fields circulating inside the uniform cavity as shown in Supplementary section IB. 

The coupled dark-bright soliton pair can be modeled by introducing an additional coupling between the probe and conjugate fields in the nonlinear Schrödinger equations for each of these fields. In contrast to the standard NLSE described above, these equations each include an additional cross-saturation term that represents the gain competition between the modes~\cite{alina_00,lamb_64}. Solutions of the coupled equations reproduce the simultaneous formation of bright–dark soliton pairs, consistent with previous theoretical predictions~\cite{zhang_22}, as discussed in detail in Supplementary Section IC.

\section{Discussion and outlook}
We have demonstrated the generation of multiple classes of solitons by harnessing strong atom–light interactions through a four-wave mixing (FWM) process. By tuning the pump parameters (power and detuning), cavity length, and the phase matching angle, we can control the atomic response - including both dispersion and third-order nonlinearity. The silica fiber used in the cavity does not significantly contribute to pulse formation because the dispersive phase accumulated by the pulses while propagating through the fiber is orders of magnitude less than that for the 1 cm long atomic medium, as detailed in the Supplemental Section IA.  

We observe the formation of bright and dark solitons, soliton crystals, simultaneous dark–bright soliton pairs, and flat-topped pulses resembling platicons. We further show that in addition to the cavity-induced modulation instability, a FWM-induced modulation instability can arise. This produces breather solitons and is clearly observed only for shorter cavity lengths where the separation between the modulation frequencies becomes resolvable.

The observed solitons originate from the Kerr effect associated with the four-wave mixing (FWM) process, rather than from conventional mode locking. Modeling of the atomic system shows that the nonlinear and dispersive lengths are of the same order of magnitude. The pulse dynamics also exhibit a strong dependence on the pump detuning, which can be explained by the theory of an atomic system interacting with a strong optical field. The linewidth of the repetition-rate spectrum for the soliton pulses exhibits a fundamentally different dependence on cavity length compared with conventional mode-locked pulses, which show a $1/L^2$ dependence on the cavity length $L$. This distinct scaling behavior is difficult to observe in other platforms because it is challenging to vary the cavity length independently while keeping other relevant parameters, such as the nonlinearity, dispersion, and gain, unchanged. Thus, the present system provides a unique way for investigating the different pulse dynamics. We observe fluctuations in the beat-note position, attributed to cavity-length variations that currently limit the soliton power spectrum linewidth to $\approx 100$~Hz. Further narrowing may be achieved by applying optical feedback from the output field, as demonstrated in Ref.~\cite{lei_24}.

In the present configuration, the resonator is constructed such that the optical feedback follows the same four-wave mixing (FWM) path as the cavity. Alternatively, the feedback can be aligned along the other arm, resulting in a phase-conjugate mirror that passively generates stable pulses alternating between the probe and conjugate frequencies~\cite{anderson_24}. In this configuration, the pulse linewidth exhibits a $1/L^2$ dependence on the cavity length similar to that for $\Delta$ = 60 MHz in Fig. 2(c). 

The solitons generated in our system arise from a parametric process. Previous work has shown that this FWM process in a single pass configuration can produce strong two-mode squeezing for specific pump detunings~\cite{cormick_08}. In our present configuration, one of the generated fields is fed back into the cavity, leaving only a single output for detection and therefore preventing measurements of the two-mode squeezing. Our next step is to extract the intracavity field using a Pockels cell to dump the cavity, enabling measurement of the two-mode squeezing between the generated fields for one round trip time. Overall, our system provides a versatile platform for preparing and studying a wide range of soliton states without requiring separately engineered devices for each regime. This flexibility is particularly valuable for quantum information and communication applications, as the solitons are generated near an atomic resonance frequency.

\section{Supplementary Material}
The supplementary material accompanying this paper provides additional details and results supporting the main text. Section A describes the numerical calculation of the dispersion and nonlinear coefficients, for the three-level atomic system. Section B uses these parameters to simulate soliton formation based on the nonlinear Schrödinger equation (NLSE), while Section C presents simulations of the dark–bright soliton pair using coupled NLSEs. Section D provides additional experimental results for the dark soliton obtained by allowing only a single field to circulate in the cavity. Section E presents numerical simulations of the effect of modulation instability for different modulation frequencies. Finally, Section F describes the calibration of the laser-scanning voltage to frequency units.

\section{Acknowledgements}
We thank Yanne K. Chembo for helpful discussions.  This work was supported by the Air Force Office of Scientific Research grant FA9550-23-1-0039. 

\section{Disclosures}
The authors declare no conflicts of interest.

\def\bibsection{\subsection*{\refname}} 
\bibliography{soliton_ref}

\end{document}